# Who Pivots Matters: Team Composition and Citation Impact

Jialin Liu[1], Ruxuan Guo[2], and Yi Bu[2,3,*]

[1] Information School, University of Wisconsin–Madison, Madison, WI 53706, U.S.A.

[2] Department of Information Management, Peking University, Beijing 100871, China

[3] Center for Informationalization and Information Management Research, Peking University, Beijing 100871, China

* Corresponding author: Yi Bu. Email: buyi@pku.edu.cn.

# Abstract

Scientists who move away from their prior work tend to receive fewer citations, a pattern known as the pivot penalty. Yet most research is produced by teams, and averaging pivots across authors can obscure how pivots are distributed within a team. We examine over 10 million multi-author papers published in 1980–2019 from OpenAlex. We measure each author’s pivot as the cosine distance between a paper’s SPECTER2 embedding and the author’s work in the preceding five years, and relate team-level pivots to subfield- and year-normalized citations. The pivot penalty is more closely associated with the team’s least-pivoting member than with its most-pivoting member. Per standard deviation of pivot, the estimated penalty for last authors is about three times that for first authors. New collaborators are associated with more citations when teams stay close to their prior work, but with a steeper penalty when teams pivot. In over 2 million papers from 2023–2024, computer science papers and papers in other fields that mention artificial intelligence show larger pivots but a smaller penalty. Even among teams with similar average pivots, then, the pivot penalty varies, with implications for how teams are assembled and how exploratory research is evaluated.

# Introduction

Science advances not only by deepening existing lines of inquiry but also by redirecting effort toward new problems (Kuhn, 1977). When starting a new project, researchers need to decide whether to move away from what they know. Such moves are central to how the scientific system adapts, yet they appear to be costly. March (1991) framed this choice as a trade-off between exploration, the pursuit of new possibilities, and exploitation, the refinement of existing competences. In science, exploitation builds on existing expertise and yields more certain returns in the short run (Leahey, 2007; Uzzi et al., 2013), whereas exploration is riskier but more likely to produce novel and transformative ideas (Arts & Fleming, 2018; Foster et al., 2015; Leahey et al., 2017). Hill et al. (2025) showed that the citation impact of a paper tends to decline the further its authors move from their previous work, a pattern they called the “pivot penalty.” The penalty appears across most scientific fields and patent classes and has grown over the past five decades.

Most research, however, is not produced by individuals alone. Teams now dominate scientific production in nearly all fields (Wuchty et al., 2007); the structure and characteristics of teams are associated with their scientific output (Lee et al., 2015; Li & Zheng, 2025; Y. Lin et al., 2023; Wu et al., 2019; F. Xu et al., 2022). Hill et al. (2025) defined pivots at the level of individual authors and aggregated them to the paper level by averaging across a paper’s authors. Yet an average can treat very different teams as equivalent. Consider two two-author papers with the same average pivot of 0.08. On one paper, both authors have a pivot of 0.08. On the other, one author has a pivot of 0.02 and the other a pivot of 0.14. The second team includes a member working in a familiar area, whereas the first does not, and such differences may shape how well a team draws on its members’ knowledge. Understanding the pivot penalty therefore requires looking inside teams.

In this paper, we examine multiple aspects of scientific teams. The first is composition, that is, how pivots are distributed within the team. If familiarity with the topic matters, is it enough for one member to have worked on it, or does it matter how far the other members move from their prior work? The second is author position. Authors in different byline positions typically take on different tasks (Larivière et al., 2016; S. Yang et al., 2017), so the association between pivot size and citation impact may differ for first and last authors. The third is collaboration history. Pivots may involve new collaborators, who can bring in knowledge of an unfamiliar area but may also add coordination costs. Beyond team structure, we also ask whether the penalty varies by research area. Prior studies suggest that the use of artificial intelligence (AI) tools is associated with higher citation impact (Gao & Wang, 2024; Hao et al., 2026), so pivots in AI-related work may follow a different pattern from pivots in general.

We analyze more than 10 million multi-author papers indexed in OpenAlex and published between 1980 and 2019. We represent each paper by its SPECTER2 embedding and measure each author’s pivot as the cosine distance between the paper’s embedding and the aggregate embedding of the author’s publications in the preceding five years. We then relate the mean, minimum, and maximum pivots within each team to five-year citation counts normalized by subfield and year. We also examine whether the pivot penalty varies with author position and the presence of new collaborators. Using a separate sample of papers published in 2023–2024, we compare the pivot penalty for AI-related and other papers within and outside computer science. By examining how the structure of pivots within teams relates to citation impact, we link research on scientists’ topic switching to studies of expertise and collaboration in scientific teams, and offer guidance for how exploratory research is organized and evaluated.

# Related Work

## Scientists’ Topic Switching and the Pivot Penalty

A growing body of work has examined how scientists move across topics. For example, most physicists change research topics over their careers but tend to remain within the same broad area (Aleta et al., 2019), and topic switching among physicists has become more common over time (Zeng et al., 2019). Jia et al. (2017) showed that the evolution of physicists’ research interests can be reproduced by a simple model based on three features: heterogeneity (scientists focus on a few core subjects and only briefly touch on others), recency (they are more likely to return to recently studied subjects), and subject proximity (when they change subjects, they tend to move to related topics).

Beyond describing these patterns, studies have also asked whether moving across topics helps or hurts scientists’ careers. Zeng et al. (2019) found that topic switching is associated with fewer citations per paper, whereas Yu et al. (2021) reported that larger changes in research direction are associated with gains in impact. X. Yang et al. (2026) partly reconciled these findings by showing that scientists who explore often but over short distances have the highest future impact. Similar trade-offs appear in invention: inventors who enter new fields produce more novel but less successful inventions (Arts & Fleming, 2018).

These mixed findings leave open whether moving away from one’s prior work is costly in general. Hill et al. (2025) examined this question at scale by analyzing over 25 million publications and 1.7 million patents. For scientific publications, they measured each author’s pivot by comparing the distribution of journals cited in a new paper with the corresponding distribution in the author’s prior work. Across nearly all fields, larger pivots were associated with lower citation impact, a pattern they termed the “pivot penalty,” and the penalty has grown over the past five decades. Because they defined pivots for individual authors and averaged them across a paper’s authors, however, it remains unclear how the distribution of pivots within a team relates to citation impact.

## Team Composition and Citation Impact

Team structure shapes the kind of science a team produces. Teams with greater expertise diversity produce more novel work and receive more citations in the long term (Lee et al., 2015; Li & Zheng, 2025; Salatino et al., 2026). Relatedly, K. Lin et al. (2025) showed that high knowledge substitutability among collaborators is negatively associated with a scientist’s research performance, whereas knowledge complementarity is positively associated with performance in small teams. These studies, however, characterize members by their past expertise and by the distances between them, not by how far each member moves for a particular paper. If a team needs only one member who is familiar with the area, the penalty should depend mainly on the member who pivots least. If unfamiliarity anywhere in the team undermines the work, it should depend on the member who pivots most. We therefore ask how the distribution of pivots within a team relates to the impact of its work:

**RQ1:** Is the pivot penalty more closely associated with the least-pivoting member or with the most-pivoting member?

Team members also play different roles. First and last authors take on a substantially larger share of tasks than middle authors (S. Yang et al., 2017). In many fields, first authors typically carry out the experiments and write the paper, whereas last authors conceive the study (Larivière et al., 2016). Therefore, the same pivot may have different implications for first and last authors. This leads to our second question:

**RQ2:** Does the pivot penalty differ depending on the byline position of the pivoting author?

Citation impact is also associated with whether coauthors have worked together before. Bu et al. (2018) found that the association between persistent collaboration and citation impact varies with team size and suggested further examining how persistent collaboration relates to changes in scientists’ research topics. Papers by fresh teams, whose members have not worked together before, are associated with greater originality and multidisciplinary impact (Zeng et al., 2021), and the relationship between team freshness and citations is inverted U-shaped (Liu et al., 2022). Furthermore, Zeng et al. (2022) found that highly cited scientists tend to bring collaborators into new topics. New ties may bring in expertise for an unfamiliar area, but they may also add coordination costs. We therefore ask:

**RQ3:** Does the presence of new collaborators weaken or strengthen the pivot penalty?

## AI as a Destination of Topic Switching

In recent years, AI-related publications have grown rapidly and now span almost every field (Hajkowicz et al., 2023), and large language models (LLMs) have accelerated this movement. In 2023, about half of the first authors of LLM papers on arXiv had never published a paper in natural language processing (Movva et al., 2024), and researchers who applied LLMs from outside AI and natural language processing (NLP) increased their share of transdisciplinary papers more than insiders did (H. Xu et al., 2025).

Moving toward AI also appears to be rewarded. Papers that use AI are more likely to become highly cited (Gao & Wang, 2024), and scientists who adopt AI tools publish more, receive more citations, and become project leaders earlier than their peers (Hao et al., 2026). In machine learning, researchers who kept to their earlier directions after the deep learning breakthrough published more papers but had lower citation impact (Bao et al., 2026).

A citation advantage for AI-related papers could nonetheless coexist with a pivot penalty: even if these papers receive more citations on average, those involving larger pivots may receive fewer citations than those involving smaller pivots. Hill et al. (2025) treated COVID-19 as a natural experiment, since it was a sudden “pull” that drew researchers into a new area. They found that the pivot penalty persisted in terms of journal placement and that none of the moderating factors they examined eliminated it. AI, however, is both a research topic and a general-purpose technology. Researchers can adopt AI methods while continuing to address familiar problems, so pivots toward AI may forgo less domain knowledge than other pivots and carry a smaller penalty. This raises our last research question:

**RQ4:** Do AI-related papers, within and outside computer science, face a different pivot penalty from other papers?

# Methodology

## Dataset

OpenAlex is the main data source for this study (Priem et al., 2022). It is a large-scale, multidisciplinary bibliographic database that provides metadata on scientific entities such as works, authors, and institutions, as well as the citation links among works. We used the OpenAlex snapshot of September 23, 2026 and restricted the data to English-language journal articles and conference papers. OpenAlex disambiguates authors based on their names, publication records, citation patterns, and ORCID records, which makes it possible to track each author’s publication history. To represent the content of each paper, we used the 768-dimensional paper embeddings from SciSciNet-v2 (Z. Lin et al., 2023), a large open dataset built on OpenAlex. SciSciNet-v2 generates these embeddings with SPECTER2, a scientific document embedding model that encodes titles and abstracts and is trained on citation links (Singh et al., 2023). Our main sample consists of papers published between 1980 and 2019 that have at least two authors and an embedding, and for which every author has at least one publication with an embedding in the preceding five years. This yielded 10,008,518 papers in total. The analysis of AI-related papers applied the same criteria to papers published in 2023–2024 (2,064,651 papers).

## Measures

### *Pivot Size*

To characterize teams by their members’ pivots, we first measured how far a paper departs from each author’s recent work (Figure 1). For author $a$ on paper $p$ published in year $y$, let $H(a, y)$ be the set of the author’s papers published in the preceding five years for which embeddings are available. The author’s past work is represented by the normalized sum of the embeddings of these papers:

$$u_{a,y} = \frac{\sum_{q \in H(a,y)} v_q}{\left\| \sum_{q \in H(a,y)} v_q \right\|} \tag{1}$$

where $v_q$ denotes the L2-normalized SPECTER2 embedding of paper $q$. The author’s pivot is then one minus the cosine similarity between paper $p$ and the author’s past work:

$$\text{pivot}_{a,p} = 1 - \cos\left(u_{a,y}, v_p\right) \tag{2}$$

We summarize the authors’ pivots on a paper with three team-level measures: the average, which captures the team’s overall pivot; the minimum, which reflects the pivot of the member who departs least from their prior work; and the maximum, which reflects the pivot of the member who departs most from their prior work.

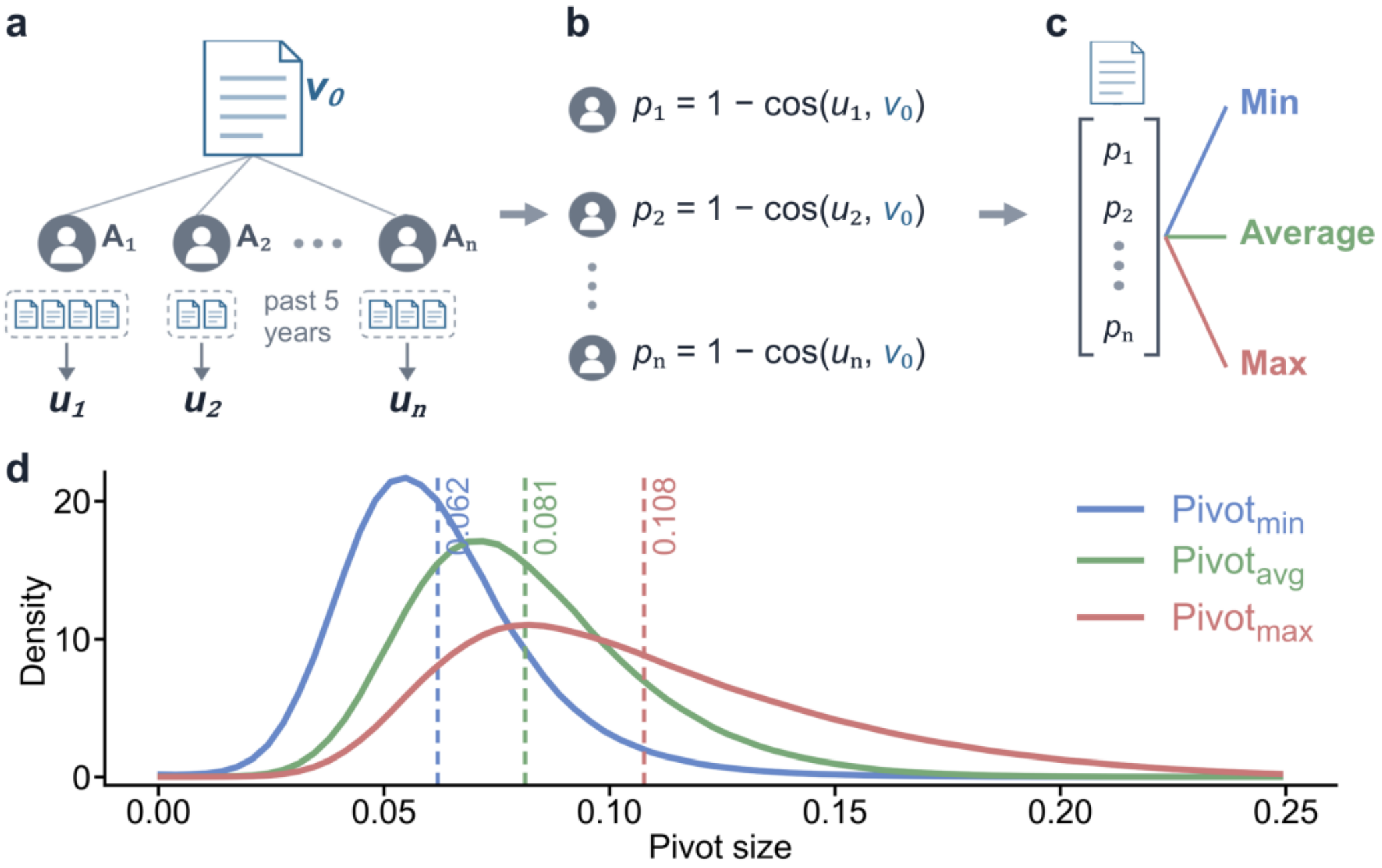

**Figure 1. (a–c)** Calculation of team-level pivot measures. **(d)** Kernel density estimates for the minimum, average, and maximum author pivots within teams. Dashed lines indicate the mean of each measure.

The distributions of the three pivot measures are shown in Figure 1d. Pivot sizes are generally small, indicating that most authors’ new papers are highly similar to their previous work in the embedding space. The minimum is concentrated around 0.05, suggesting that teams usually include a member who largely continues their previous direction, whereas the maximum peaks further to the right and has a long right tail. Thus, many teams include at least one member who departs substantially from their previous direction. Because pivot sizes are densely concentrated within a narrow range, we divided them into deciles in later analyses and compared citation impact across deciles. We also standardized pivot sizes using z-scores in each regression model, so a one-unit increase in a standardized pivot measure corresponds to one standard deviation (SD) of that measure.

We conducted several robustness checks on the measurement of pivot size. First, we used all of an author’s prior publications instead of only those published in the preceding five years (Figure S4). Second, our main approach requires every author to have at least one prior paper with an embedding in the preceding five years, and therefore excludes papers in which at least one author does not meet this requirement. In the robustness check, we added these papers back in two ways. In one, we assigned each such author the average author pivot in the same year and subfield (Figure S5). In the other, we computed the team pivot measures only over authors who have a pivot, excluded papers in which no author has one, and controlled for the share of authors with a pivot in all regressions (Figure S6). Third, following the approach of Hill et al. (2025), we built the representation vector from the distribution of journals cited by each paper instead of from the embedding of its title and abstract (Figure S7).

### ***Citation Impact***

Our outcome variable is the number of citations a paper receives within five years of publication ($c_5$). Because citation rates differ across fields and periods, we normalized $c_5$ by dividing it by the mean $c_5$ of all papers published in the same year and OpenAlex subfield. A normalized $c_5$ ($\tilde{c}_5$) of 1 thus equals the average for the paper’s year and subfield. For robustness checks, we constructed two-year and ten-year citation windows in the same way; the ten-year window is used only for papers published in or before 2015 (Figure S2). We also identified hit papers, defined as papers whose $c_5$ ranks in the top 1%, 5%, or 10% of their year and subfield (Figure S3).

### ***Collaboration Freshness***

Using the OpenAlex coauthorship records, we measured the extent to which a paper’s authors have not worked together before, following the team freshness indicators proposed by Zeng et al. (2021). Prior collaboration is identified from all coauthored papers in OpenAlex published in years before the focal paper. We consider freshness at two levels. Node freshness is the share of a paper’s authors who have never published with any of its other authors before, and edge freshness is the share of coauthor pairs publishing together for the first time. A paper with node freshness above zero thus includes at least one member who has no prior coauthored paper with any other team member; we refer to such papers as having a new collaborator.

### ***AI-Related Papers***

For the analysis of AI-related papers, we distinguish four groups of papers published in 2023–2024. Computer science (CS) papers are defined as papers whose OpenAlex primary field is Computer Science; we split them into papers whose primary subfield is Artificial Intelligence or Computer Vision and Pattern Recognition (CS-AI papers) and papers in other computer science subfields (CS-other papers). For non-CS papers, we adapted a list of AI terms (Table S1) from Ding et al. (2025), and a paper counts as AI-related if its title or abstract contains any of these terms. The sample contains 86,225 CS-AI papers, 73,683 CS-other papers, 100,794 non-CS-AI-related papers, and 1,803,949 non-CS-other papers.

## Regression Analysis

### *Baseline Model*

We estimated ordinary least squares (OLS) regressions of citation impact on team average pivot with fixed effects. The dependent variable is $\log(1 + \tilde{c}_{5,p})$, where $\tilde{c}_{5,p}$ denotes the normalized $c_5$ of paper $p$. Our baseline model for paper $p$ is:

$$
\begin{aligned}
\log(1 + \tilde{c}_{5,p}) = {} & \beta z(\text{team_average_pivot}_p) \\
& + \gamma \log(\text{author_historical_publications}_p) + \alpha_{s,y} + \delta_n + \varepsilon_p
\end{aligned}
\tag{3}
$$

where $\text{author_historical_publications}_p$ is a control variable defined as the mean number of papers published by the authors of $p$ in the five years preceding $p$. The terms $\alpha_{s,y}$ and $\delta_n$ denote year–subfield and team-size fixed effects, respectively, and $z(\cdot)$ denotes z-score standardization. Standard errors are clustered by subfield. Models were estimated with pyfixest (version 0.60.0) in Python 3.13 (The PyFixest Authors, 2025).

### *Regression Model for Team Composition*

To examine team composition, we included both the minimum and the maximum author pivot in the regression model:

$$
\begin{aligned}
\log(1 + \tilde{c}_{5,p}) = {} & \beta_{\min} z(\text{min_pivot}_p) + \beta_{\max} z(\text{max_pivot}_p) \\
& + \gamma \log(\text{author_historical_publications}_p) + \alpha_{s,y} + \delta_n + \varepsilon_p
\end{aligned}
\tag{4}
$$

As an additional specification, we added first-author fixed effects. Because these fixed effects drop papers whose first author appears as first author only once in the sample, we did not include these fixed effects in the subsequent models.

### *Regression Model for Author Position*

In the author-position analysis, we included only publications with at least three authors and added the pivots of the first author, the middle authors, and the last author. If a paper had multiple middle authors, we used their average pivot:

$$
\begin{aligned}
\log(1 + \tilde{c}_{5,p}) = {} & \beta_{\text{first}} z(\text{first_author_pivot}_p) \\
& + \beta_{\text{middle}} z(\text{middle_author_pivot}_p) + \beta_{\text{last}} z(\text{last_author_pivot}_p) \\
& + \beta_{\text{min}} z(\text{min_pivot}_p) + \beta_{\text{max}} z(\text{max_pivot}_p) \\
& + \gamma \log(\text{author_historical_publications}_p) + \alpha_{s,y} + \delta_n + \varepsilon_p
\end{aligned}
\tag{5}
$$

We first entered the three position-specific pivots together and then added the team’s minimum and maximum pivots.

### ***Regression Model for New Collaborations***

To estimate the moderating role of new collaboration, we added a $\text{new_collaboration}_p$ variable and its interaction with standardized team average pivot to the regression model. This variable is, in separate models, a binary new-collaborator indicator, standardized node freshness, or standardized edge freshness. The regression model is:

$$
\begin{aligned}
\log(1 + \tilde{c}_{5,p}) = {} & \beta_1 z(\text{team_average_pivot}_p) + \beta_2 \text{new_collaboration}_p \\
& + \beta_3 z(\text{team_average_pivot}_p) \times \text{new_collaboration}_p \\
& + \gamma \log(\text{author_historical_publications}_p) + \alpha_{s,y} + \delta_n + \varepsilon_p
\end{aligned}
\tag{6}
$$

where the interaction coefficient $\beta_3$ captures how the association between team average pivot and citation impact varies with new collaboration.

### ***Regression Model for AI-Related Papers***

To examine whether the association between team average pivot and citation impact differs across groups of papers, we jointly included binary indicators for the three groups (CS-AI, CS-other, and non-CS-AI-related) and their interactions with standardized team average pivot, so that each group is compared with the same reference group (non-CS-other). The regression model is as follows:

$$
\begin{aligned}
\log(1 + \tilde{c}_{2,p}) = {} & \beta_1 z(\text{team_average_pivot}_p) + \sum_g \beta_{2g} G_{g,p} \\
& + \sum_g \beta_{3g} G_{g,p} \times z(\text{team_average_pivot}_p) \\
& + \gamma \log(\text{author_historical_publications}_p) + \alpha_{s,y} + \delta_n + \varepsilon_p
\end{aligned}
\tag{7}
$$

Here $G_{g,p}$ is a binary variable indicating whether paper $p$ belongs to group $g$ (CS-AI, CS-other, or non-CS-AI-related). $\beta_{3g}$ is the group’s interaction coefficient, capturing how the association between team average pivot and citation impact for group $g$ differs from that for the reference group. Because the observation window is too short to compute five-year citations for papers published in 2023–2024, we use $\log(1 + \tilde{c}_{2,p})$ as the outcome here. Also, because the two computer science groups are defined by OpenAlex primary subfield, their main effects are absorbed by the year–subfield fixed effects, and only their interactions are identified.

# Results

## The Pivot Penalty and the Team’s Least-Pivoting Member

Papers whose teams pivot further from their prior work receive fewer citations. As shown in Figure 2a, citations decline steadily with team average pivot. From the lowest to the highest decile, mean normalized $c_5$ falls from 1.53 to 0.83. Next, we ask how this pattern varies with team composition, focusing on the authors with the highest and the lowest pivot sizes. The heatmap in Figure 2b shows mean normalized $c_5$ for each combination of minimum- and maximum-pivot deciles. Within each maximum-pivot decile, normalized $c_5$ declines steeply as minimum pivot increases (e.g., from 1.41 to 0.56 in the top maximum-pivot decile). Within each minimum-pivot decile, by contrast, it varies by at most 0.13. Citation impact is thus more closely associated with the pivot of the least-pivoting author than with that of the most-pivoting author.

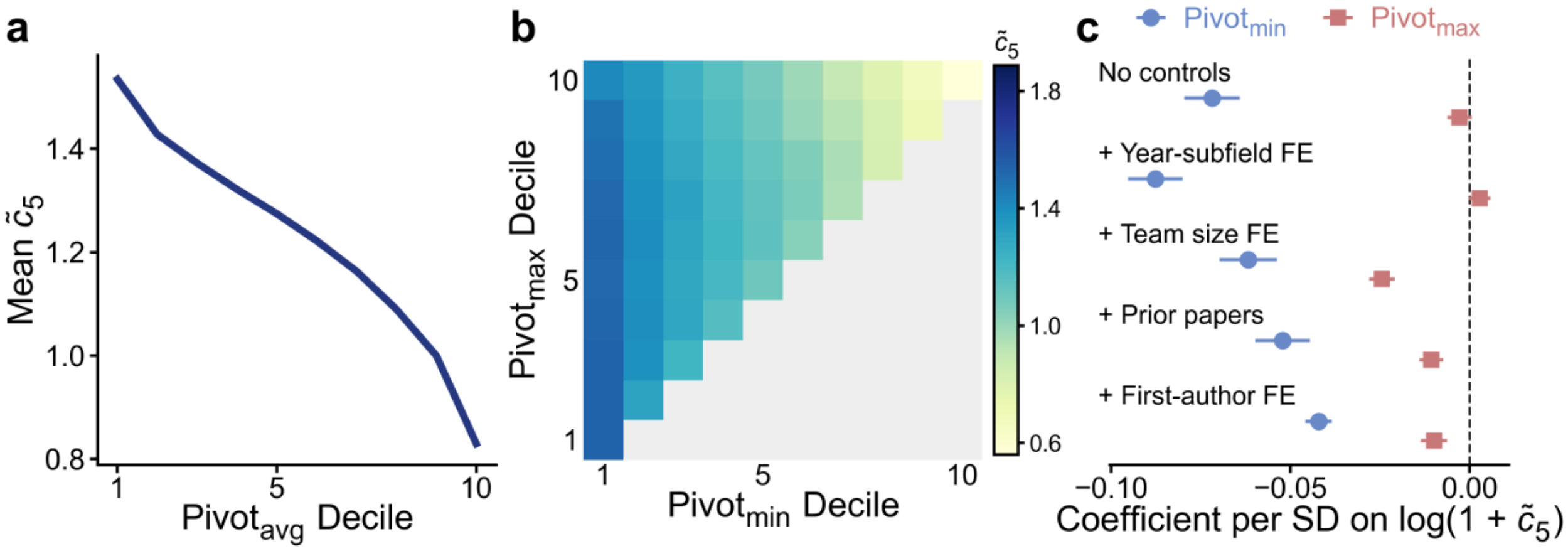

**Figure 2.** **(a)** Mean normalized $c_5$ by decile of team average pivot. Shaded areas denote 95% confidence intervals; here and in subsequent figures, they are often narrower than the line width. **(b)** Mean normalized $c_5$ by decile of team minimum pivot and team maximum pivot. **(c)** Coefficients of standardized minimum and maximum pivot from regressions of $\log(1 + \tilde{c}_5)$, adding controls one at a time: year–subfield fixed effects, team-size fixed effects, the log of the mean number of prior papers per author, and first-author fixed effects. Error bars show 95% confidence intervals; standard errors are clustered by subfield.

Regression analyses further support these descriptive observations. Figure 2c reports the coefficients from models that progressively add fixed effects and control variables. The coefficient on minimum pivot is negative and significant in every specification, ranging from −0.087 to −0.042, whereas the coefficient on maximum pivot is much smaller in magnitude (−0.025 to +0.002). With first-author fixed effects, which compare papers led by the same first author, a one-SD increase in minimum pivot is associated with a 0.042 decrease in $\log(1 + \tilde{c}_5)$, about four times the magnitude of the coefficient for maximum pivot (−0.010).

The minimum-pivot coefficient is negative in all 26 OpenAlex fields (Figure S1). It is largest in magnitude in biomedical fields, such as Immunology and Microbiology, Medicine, and Biochemistry, Genetics and Molecular Biology, and smallest in Computer Science, Materials Science, Mathematics, and Engineering. In the life and health sciences and in Chemistry, the maximum-pivot coefficient is close to zero ($-0.013$ to $+0.011$), so the penalty is concentrated in the least-pivoting member. By contrast, in six fields (Computer Science; Business, Management and Accounting; Economics, Econometrics and Finance; Decision Sciences; Earth and Planetary Sciences; Mathematics), the two coefficients are similar in magnitude and their difference is not statistically significant.

The stronger association with minimum pivot is robust to alternative outcomes, including two- and ten-year citation windows (Figure S2) and the likelihood of becoming a hit paper in the top 1%, 5%, or 10% (Figure S3); to measuring pivot against authors’ full publication histories (Figure S4); to including papers with missing author pivots (Figures S5 and S6); and to measuring pivot using journals in the reference list (Figure S7).

## The Pivot Penalty by Author Position

Having shown that the pivot penalty is largely associated with the team’s least-pivoting member, we next ask how the pivot penalty varies by byline position. We first selected papers with at least three authors and compared the pivot sizes of authors in different positions. Mean pivot size generally declines with team size for all three author positions. On average, the last author pivots least at every team size shown, and the first author pivots less than the middle authors in teams of five or more (Figure 3a).

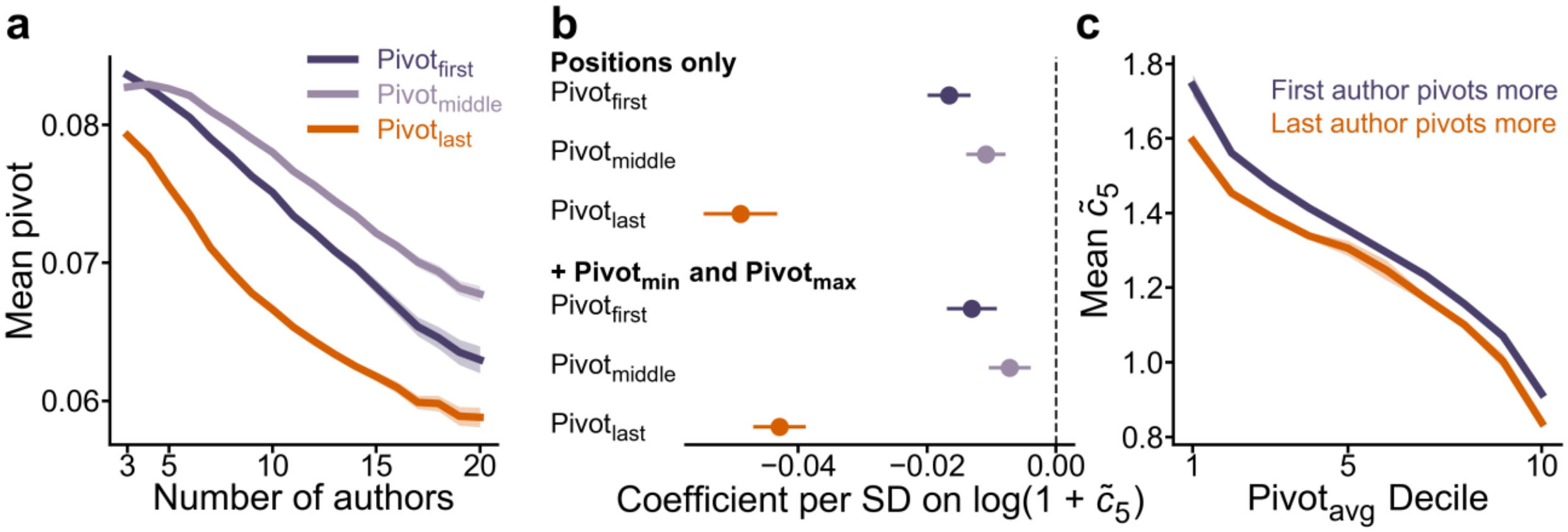

**Figure 3. (a)** Mean pivot of the first author, the middle authors (averaged within each paper), and the last author by team size. **(b)** Coefficients of standardized first-, middle-, and last-author pivot from regressions of $\log(1 + \tilde{c}_5)$, with and without controls for the team’s minimum and maximum pivots. **(c)** Mean normalized $c_5$ by decile of team average pivot, for papers in which the first author pivots more than the last author and papers in which the last author pivots more. Papers with equal first- and last-author pivot are excluded. Shaded areas and error bars denote 95% confidence intervals; standard errors are clustered by subfield.

Pivots by the last author are more strongly associated with the citation penalty than pivots by other members (Figure 3b). A one-SD increase in last-author pivot is associated with a 0.049 decrease in $\log(1 + \tilde{c}_5)$, about three times the magnitude of the coefficient for first-author pivot (−0.017) and more than four times that of middle-author pivot (−0.011). One possibility is that this finding simply reflects the smaller average pivot of last authors (Figure 3a). To address this possibility, we added team minimum and maximum pivot to the regression models. All three coefficients shrink slightly, yet the last-author coefficient (−0.043) is still larger in magnitude than the other two (first author: −0.013; middle author: −0.007). The result suggests that the last author’s pivot is associated with citation impact even after accounting for the team’s minimum pivot.

Even within a decile of team average pivot, citation impact varies with who pivots. We split papers by whether the first or the last author pivots more. Citation impact declines with team average pivot in both groups. Yet in every decile, papers in which the first author pivots more are cited more than papers in which the last author pivots more (Figure 3c).

Taken together, these results indicate that the last author pivots least on average but has the largest pivot penalty. This distinctive role of last authors may arise because, in many fields, last authors are typically senior researchers who often serve as corresponding authors or principal investigators. They often lead the group, secure funding, and are familiar with the area (Baerlocher et al., 2007; Duffy, 2017). As a robustness check, we reran the analyses using corresponding authors instead of last authors, taking the average pivot when a paper has multiple corresponding authors. The results are very similar (Figure S8).

## The Pivot Penalty and New Collaborations

In this section, we examine whether new coauthorships are associated with the pivot penalty. We find a positive relationship between collaboration freshness and team average pivot: the higher the share of new collaborators or new coauthorship links, the greater the team average pivot (Figure 4a). However, the curves depart slightly from this pattern at the highest node freshness and the lowest edge freshness. This may be due to different team sizes, because team size constrains the values freshness can take and is itself associated with pivot (Figure 3a). When we split papers into three team-size groups, team average pivot generally rises with both indicators within each group (Figure S9).

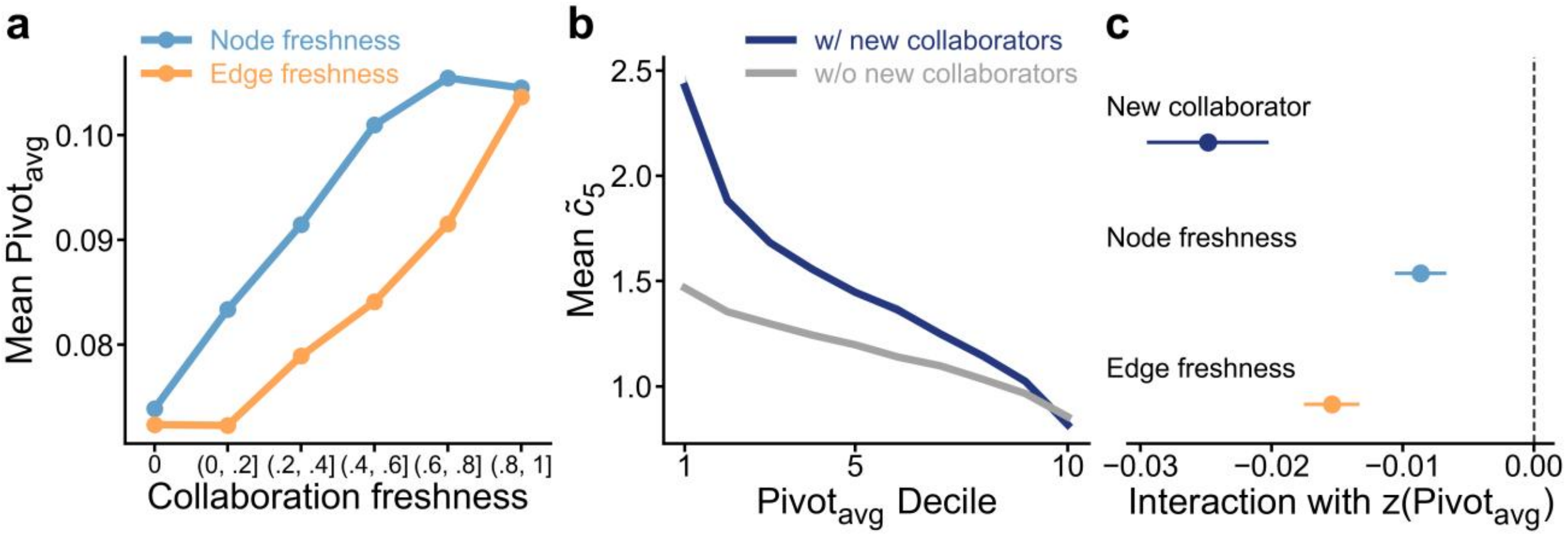

**Figure 4.** **(a)** Mean team average pivot by bin of node freshness and edge freshness. **(b)** Mean normalized $c_5$ by decile of team average pivot for papers with a new collaborator (node freshness > 0) and without one (node freshness = 0). **(c)** Interaction coefficients between standardized team average pivot and, in separate models, a new-collaborator indicator, standardized node freshness, and standardized edge freshness. Shaded areas and error bars denote 95% confidence intervals; standard errors are clustered by subfield.

Papers with at least one new collaborator receive more citations when the team stays close to its prior work, but this advantage disappears as team average pivot increases (Figure 4b). In the lowest decile of team average pivot, papers with a new collaborator have a mean normalized $c_5$ of 2.42, against 1.47 for papers without one. Their citations fall faster with pivot, however, and in the highest decile they are even slightly lower on average (0.82 against 0.86).

Regression models with interaction terms further support these findings (Figure 4c). Among teams without a new collaborator, a one-SD increase in team average pivot is associated with a 0.054 decrease in $\log(1 + \tilde{c}_5)$. For teams with a new collaborator, the estimated slope is 0.025 more negative. The interactions with node freshness (−0.009) and edge freshness (−0.015) are also negative and significant. All three interaction estimates remain negative within each team-size group (Figure S9), and all are significant at $p < 0.001$ except the new-collaborator interaction for teams with 11 or more authors (−0.010, $p = 0.07$).

Because our main sample requires every author to have published in the preceding five years, new collaborators here are researchers with prior publications who have not previously coauthored a paper with any other team member. When we add back papers with authors who lack a pivot, the citation advantage of papers with new collaborators diminishes or disappears, and the negative interactions weaken, disappear, or even reverse in sign (Figures S5 and S6). Our findings on new collaboration therefore apply mainly to collaborations among researchers with prior publications.

## The Pivot Penalty in Computer Science and AI-Related Research

We next turn to the team’s research area and focus on the pivot penalty for AI-related papers published between 2023 and 2024. We find that AI-related papers have a higher team average pivot (Figure 5a): within computer science, mean team pivot is 0.094 for papers in AI subfields, against 0.086 for other computer science papers; outside computer science, it is 0.086 for papers with AI terms, against 0.076 for papers without them. Outside computer science, this gap may reflect researchers moving beyond their prior expertise to study or apply AI methods. Within computer science, AI subfields changed rapidly with the rise of LLMs, so even researchers who stayed in AI may have moved to topics unlike their earlier work. Computer science papers outside AI subfields also pivot more than non-CS papers without AI terms, which may reflect the frequent topic switching within computer science.

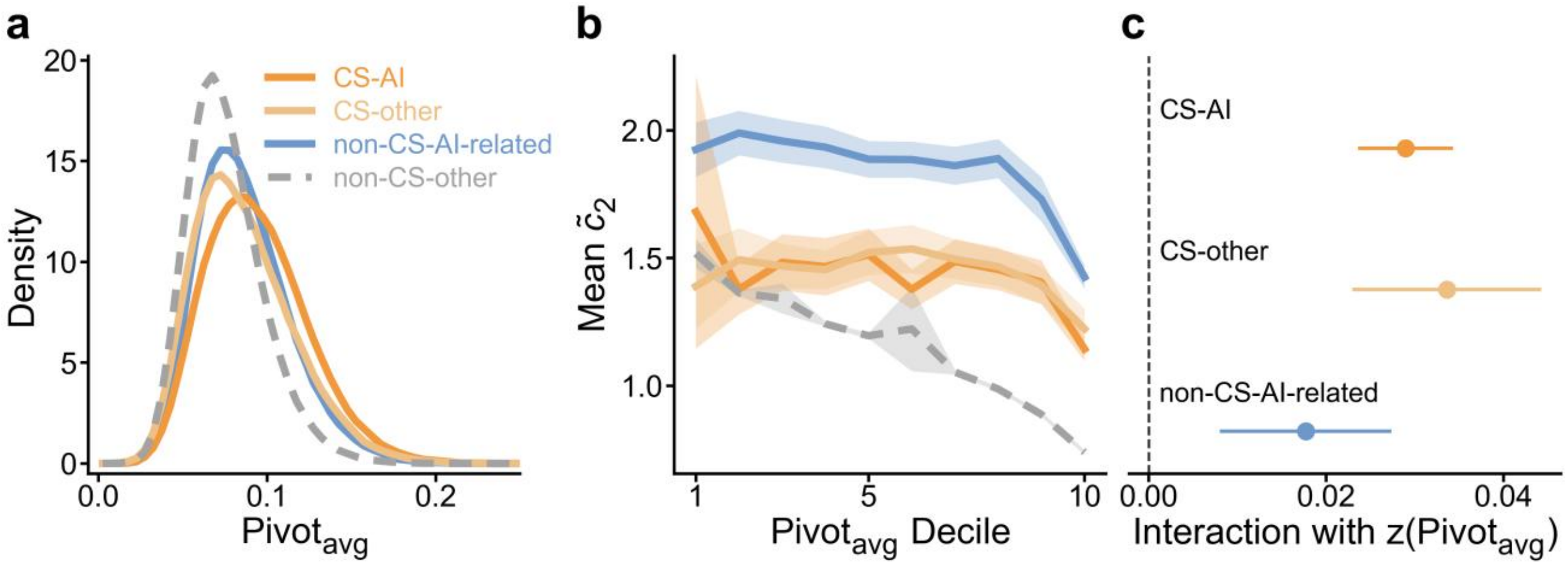

**Figure 5. (a)** Kernel density of team average pivot for four groups of papers. **(b)** Mean normalized $c_2$ by decile of team average pivot. **(c)** Interaction coefficients between standardized team average pivot and the group indicators, estimated jointly with non-CS-other papers as the reference group. Shaded areas and error bars denote 95% confidence intervals; standard errors are clustered by subfield.

Citations of computer science and AI-related papers decline much less with pivot (Figure 5b). In the reference group (non-CS-other), normalized $c_2$ falls from 1.52 in the lowest decile of team average pivot to 0.74 in the highest. Non-CS-AI-related papers have the highest normalized citations, consistent with the citation advantage of AI topics reported in previous studies (Gao & Wang, 2024; Hao et al., 2026). Their citations stay at 1.86–1.99 across the first eight deciles and fall to 1.43 in the highest. Similarly, mean normalized citations for both computer science groups stay roughly flat at 1.38–1.54 from the second to the ninth decile and drop in the highest decile. In all three groups, citations vary little across most of the pivot range and drop mainly at the highest pivots, suggesting that both computer science papers and AI-related papers in other fields face a smaller penalty for moderate pivots.

Regression results further support these findings (Figure 5c). In the reference group, a one-SD increase in team average pivot is associated with a 0.059 decrease in $\log(1 + \tilde{c}_2)$. The interaction is significantly positive in all three groups (+0.018 for non-CS-AI-related papers;

+0.029 for CS-AI papers; +0.034 for CS-other papers; $p < 0.001$), indicating a smaller pivot penalty. Within computer science, papers in and outside the AI subfields face similar penalties, suggesting that the smaller penalty reflects a pattern of computer science as a field rather than merely of AI research. Outside computer science, AI-related papers face a penalty about 30% smaller than that for papers without these AI keywords.

# Discussion and Conclusion

This study examined the relationship between team composition and citation impact by analyzing author pivots across more than 10 million papers. One of our main findings is that in most fields the pivot penalty is more closely associated with the team’s least-pivoting member than with its most-pivoting member. This finding complements studies of expertise diversity and knowledge complementarity (Lee et al., 2015; Li & Zheng, 2025; K. Lin et al., 2025). While existing literature compares team members’ areas of expertise with one another, we compare the topic of a paper with each coauthor’s prior work. Uzzi et al. (2013) showed that papers grounded mainly in conventional combinations of prior work, with only a small injection of novelty, are the most likely to achieve high impact. At the team level, a member who stays close to their prior work may contribute the domain knowledge and methods that others need as they enter an unfamiliar area.

We also found that, among byline positions, last-author pivots carry the largest penalty, about three times that of first-author pivots. This difference persisted after we controlled for the team’s minimum and maximum pivots. In fields where author order reflects the division of labor, last authors often conceive the study, secure funding, and lead the group (Baerlocher et al., 2007; Duffy, 2017; Larivière et al., 2016; S. Yang et al., 2017). When last authors pivot, their prior experience may offer less guidance in selecting research problems and designing the study. A paper may also lose a reputational signal, because the community tends to credit a paper to the coauthors whose past work is most closely related to it (Shen & Barabási, 2014). In our main sample, a new collaborator is associated with more citations when a team stays close to its prior work, but with a steeper penalty when the team pivots. This may reflect coordination costs. Members entering a new area may lack a shared understanding of the problem and its vocabulary. New collaborators may also lack established routines for dividing work and knowing who knows what (Huckman et al., 2009). A team entering a new area with new collaborators must develop a shared vocabulary and working routines at the same time, which may limit how well it integrates its members’ knowledge.

Finally, in the 2023–2024 sample, computer science papers and AI-related papers in other fields had larger average pivots but a smaller two-year citation penalty. One possible explanation concerns the use of AI as a research method across disciplines. Studies of the Microsoft Kinect, which sharply lowered the cost of motion-sensing research, offer a parallel: after its release, researchers pursued ideas further from their prior work, especially those outside the original area (Furman & Teodoridis, 2020), and teams relied less on area specialists (Teodoridis, 2018). Outside computer science, AI may ease the burden of knowledge (Jones, 2009) when working in an unfamiliar area, and AI-related papers can draw attention from both their home field and the broader AI community (Gao & Wang, 2024; Hao et al., 2026). Within computer science, papers in and outside AI subfields faced similarly small penalties, which may instead reflect frequent topic switching in a field with fast-moving frontiers and short publication and citation cycles. Moreover, a smaller citation penalty does not imply that pivots toward AI are more valuable. If researchers anticipate a citation advantage for AI-related work, they may increasingly converge on the same tools and problems, narrowing collective scientific focus and impeding innovation (Hao et al., 2026).

These findings speak to ongoing efforts to make changing research directions less costly. Programs that encourage researchers to take on new problems could attend to team composition, for example by supporting collaborations that pair newcomers with established researchers in the target area. Several funding programs already do so. The Simons Foundation’s Pivot Fellowship gives scientists a year of mentorship from an expert in the field they move into (Simons Foundation, 2025), and the NSF Mid-Career Advancement program requires applicants to work with a partner and encourages partners from outside the applicant’s own discipline (National Science Foundation, 2022). Furthermore, because the pivot penalty may partly reflect visibility and credit allocation, evaluators should be cautious when judging exploratory work by its short-term citation impact, especially work by senior researchers entering new areas (Milojević, 2025).

Our findings also have implications for the bibliometric measurement of scientists’ topic switching. A pivot is defined at the author-paper level, whereas citations are counted at the paper level. The same paper may represent a substantial departure from one author’s previous research and a continuation of another’s. Moreover, interchanging the pivots of the first and last authors would leave the team’s average, minimum, and maximum pivots unchanged. Yet, even within the same decile of team average pivot, citation impact varies with the relative pivot sizes of the first and last authors (Figure 3c). This suggests that bibliometric studies of topic switching may benefit from retaining information on both the distribution of individual pivots and the byline positions of the authors involved.

This study has several limitations. First, our main sample requires every author of a paper to have at least one publication with an embedding in the preceding five years. Papers with any author who lacks such a record, such as a doctoral student publishing for the first time, are excluded, so our sample overrepresents teams of established researchers. We addressed missing pivots by imputing the year–subfield mean (Figure S5) or by aggregating only observed pivots and controlling for the share of authors with an observed pivot (Figure S6). However, neither approach distinguishes junior authors from other authors without a recent publication record. Second, our analyses are observational and cannot establish causal effects. We did not directly examine the mechanisms behind our findings, such as how teams form or how credit is allocated.

Third, our measures depend on OpenAlex author disambiguation. If one scientist’s publications are split across several author profiles, that person may appear to lack prior work or to be collaborating with a coauthor for the first time. If several people are merged into one profile, their pivots may be inflated.

## Acknowledgments

The authors would like to thank all members of the Metascience Research Lab (MSRL) at the University of Wisconsin–Madison and all members of the Knowledge Discovery (KD) lab at Peking University for their insightful comments.

## Data Availability Statement

The two main datasets used in this study are publicly available. The OpenAlex snapshot is available at https://help.openalex.org/access/snapshot/. SciSciNet-v2 is available at https://northwestern-cssi.github.io/sciscinet/. The code can be accessed via GitHub at https://github.com/Jialin-Liu-Leon/pivot-team.

## Generative AI Usage Statement

GPT-6.3 was used for language polishing. The authors take full responsibility for the content of the manuscript.

## References

Aleta, A., Meloni, S., Perra, N., & Moreno, Y. (2019). Explore with caution: Mapping the evolution of scientific interest in physics. *EPJ Data Science*, *8*(1), Article 27. https://doi.org/10.1140/epjds/s13688-019-0205-9

Arts, S., & Fleming, L. (2018). Paradise of novelty—or loss of human capital? Exploring new fields and inventive output. *Organization Science*, *29*(6), 1074–1092. https://doi.org/10.1287/orsc.2018.1216

Baerlocher, M. O., Newton, M., Gautam, T., Tomlinson, G., & Detsky, A. S. (2007). The meaning of author order in medical research. *Journal of Investigative Medicine*, *55*(4), 174–180. https://doi.org/10.2310/6650.2007.06044

Bao, H., Lu, B., & Li, K. (2026). *Persistence paradox in dynamic science: Evidence from the deep learning revolution* (arXiv:2506.22729). arXiv. https://doi.org/10.48550/arXiv.2506.22729

Bu, Y., Ding, Y., Liang, X., & Murray, D. S. (2018). Understanding persistent scientific collaboration. *Journal of the Association for Information Science and Technology*, *69*(3), 438–448. https://doi.org/10.1002/asi.23966

Ding, L., Lawson, C., & Shapira, P. (2025). Rise of generative artificial intelligence in science. *Scientometrics*, *130*(9), 5093–5114. https://doi.org/10.1007/s11192-025-05413-z

Duffy, M. A. (2017). Last and corresponding authorship practices in ecology. *Ecology and Evolution*, *7*(21), 8876–8887. https://doi.org/10.1002/ece3.3435

Foster, J. G., Rzhetsky, A., & Evans, J. A. (2015). Tradition and innovation in scientists’ research strategies. *American Sociological Review*, *80*(5), 875–908. https://doi.org/10.1177/0003122415601618

Furman, J. L., & Teodoridis, F. (2020). Automation, research technology, and researchers’ trajectories: Evidence from computer science and electrical engineering. *Organization Science*, *31*(2), 330–354. https://doi.org/10.1287/orsc.2019.1308

Gao, J., & Wang, D. (2024). Quantifying the use and potential benefits of artificial intelligence in scientific research. *Nature Human Behaviour*, *8*(12), 2281–2292. https://doi.org/10.1038/s41562-024-02020-5

Hajkowicz, S., Sanderson, C., Karimi, S., Bratanova, A., & Naughtin, C. (2023). Artificial intelligence adoption in the physical sciences, natural sciences, life sciences, social sciences and the arts and humanities: A bibliometric analysis of research publications from 1960–2021. *Technology in Society*, *74*, Article 102260. https://doi.org/10.1016/j.techsoc.2023.102260

Hao, Q., Xu, F., Li, Y., & Evans, J. (2026). Artificial intelligence tools expand scientists’ impact but contract science’s focus. *Nature*, *649*(8099), 1237–1243. https://doi.org/10.1038/s41586-025-09922-y

Hill, R., Yin, Y., Stein, C., Wang, X., Wang, D., & Jones, B. F. (2025). The pivot penalty in research. *Nature*, *642*(8069), 999–1006. https://doi.org/10.1038/s41586-025-09048-1

Huckman, R. S., Staats, B. R., & Upton, D. M. (2009). Team familiarity, role experience, and performance: Evidence from Indian software services. *Management Science*, *55*(1), 85–100. https://doi.org/10.1287/mnsc.1080.0921

Jia, T., Wang, D., & Szymanski, B. K. (2017). Quantifying patterns of research-interest evolution. *Nature Human Behaviour*, *1*(4), Article 0078. https://doi.org/10.1038/s41562-017-0078

Jones, B. F. (2009). The burden of knowledge and the “death of the Renaissance man”: Is innovation getting harder? *The Review of Economic Studies*, *76*(1), 283–317. https://doi.org/10.1111/j.1467-937X.2008.00531.x

Kuhn, T. S. (1977). *The essential tension: Selected studies in scientific tradition and change*. University of Chicago Press. https://doi.org/10.7208/chicago/9780226217239.001.0001

Larivière, V., Desrochers, N., Macaluso, B., Mongeon, P., Paul-Hus, A., & Sugimoto, C. R. (2016). Contributorship and division of labor in knowledge production. *Social Studies of Science*, *46*(3), 417–435. https://doi.org/10.1177/0306312716650046

Leahey, E. (2007). Not by productivity alone: How visibility and specialization contribute to academic earnings. *American Sociological Review*, *72*(4), 533–561. https://doi.org/10.1177/000312240707200403

Leahey, E., Beckman, C. M., & Stanko, T. L. (2017). Prominent but less productive: The impact of interdisciplinarity on scientists’ research. *Administrative Science Quarterly*, *62*(1), 105–139. https://doi.org/10.1177/0001839216665364

Lee, Y.-N., Walsh, J. P., & Wang, J. (2015). Creativity in scientific teams: Unpacking novelty and impact. *Research Policy*, *44*(3), 684–697. https://doi.org/10.1016/j.respol.2014.10.007

Li, W., & Zheng, H. (2025). *Expertise diversity of teams predicts originality and long-term impact in science and technology* (arXiv:2210.04422). arXiv. https://doi.org/10.48550/arXiv.2210.04422

Lin, K., Hu, B., Li, Z., Bu, Y., & Dong, X. (2025). Knowledge substitutability and complementarity in scientific collaboration. *Journal of Informetrics*, *19*(1), Article 101601. https://doi.org/10.1016/j.joi.2024.101601

Lin, Y., Frey, C. B., & Wu, L. (2023). Remote collaboration fuses fewer breakthrough ideas. *Nature*, *623*(7989), 987–991. https://doi.org/10.1038/s41586-023-06767-1

Lin, Z., Yin, Y., Liu, L., & Wang, D. (2023). SciSciNet: A large-scale open data lake for the science of science research. *Scientific Data*, *10*(1), Article 315. https://doi.org/10.1038/s41597-023-02198-9

Liu, M., Jaiswal, A., Bu, Y., Min, C., Yang, S., Liu, Z., Acuña, D., & Ding, Y. (2022). Team formation and team impact: The balance between team freshness and repeat collaboration. *Journal of Informetrics*, *16*(4), Article 101337. https://doi.org/10.1016/j.joi.2022.101337

March, J. G. (1991). Exploration and exploitation in organizational learning. *Organization Science*, *2*(1), 71–87. https://doi.org/10.1287/orsc.2.1.71

Milojević, S. (2025). Shifting research focus comes with the risk of reduced impact. *Nature*, *642*(8069), 870–871. https://doi.org/10.1038/d41586-025-01448-7

Movva, R., Balachandar, S., Peng, K., Agostini, G., Garg, N., & Pierson, E. (2024). Topics, authors, and institutions in large language model research: Trends from 17K arXiv papers. *Proceedings of the 2024 Conference of the North American Chapter of the Association for Computational Linguistics: Human Language Technologies (Volume 1: Long Papers)*, 1223–1243. https://doi.org/10.18653/v1/2024.naacl-long.67

National Science Foundation. (2022, November 1). *FAQ: Mid-career advancement (MCA) (NSF 22-603)*. https://www.nsf.gov/funding/information/faq-mid-career-advancement-mca-nsf-

22-603

Priem, J., Piwowar, H., & Orr, R. (2022). *OpenAlex: A fully-open index of scholarly works, authors, venues, institutions, and concepts* (arXiv:2205.01833). arXiv. https://doi.org/10.48550/arXiv.2205.01833

Salatino, A., Osborne, F., Recupero, D. R., Angioni, S., & Motta, E. (2026). Does diversity of expertise drive citation impact? Evidence from computer science. *Scientometrics*, *131*(2), 1119–1146. https://doi.org/10.1007/s11192-026-05560-x

Shen, H.-W., & Barabási, A.-L. (2014). Collective credit allocation in science. *Proceedings of the National Academy of Sciences*, *111*(34), 12325–12330. https://doi.org/10.1073/pnas.1401992111

Simons Foundation. (2025, August 25). *From fungi to qubits, Pivot Fellows share findings in their new fields*. https://www.simonsfoundation.org/news/from-fungi-to-qubits-pivot-fellows-share-findings-in-their-new-fields/

Singh, A., D’Arcy, M., Cohan, A., Downey, D., & Feldman, S. (2023). SciRepEval: A multi-format benchmark for scientific document representations. *Proceedings of the 2023 Conference on Empirical Methods in Natural Language Processing*, 5548–5566. https://doi.org/10.18653/v1/2023.emnlp-main.338

Teodoridis, F. (2018). Understanding team knowledge production: The interrelated roles of technology and expertise. *Management Science*, *64*(8), 3625–3648. https://doi.org/10.1287/mnsc.2017.2789

The PyFixest Authors. (2025). *pyfixest: Fast high-dimensional fixed effect estimation in Python* (Version 0.60.0) [Computer software]. https://github.com/py-econometrics/pyfixest

Uzzi, B., Mukherjee, S., Stringer, M., & Jones, B. (2013). Atypical combinations and scientific impact. *Science*, *342*(6157), 468–472. https://doi.org/10.1126/science.1240474

Wu, L., Wang, D., & Evans, J. A. (2019). Large teams develop and small teams disrupt science and technology. *Nature*, *566*(7744), 378–382. https://doi.org/10.1038/s41586-019-0941-9

Wuchty, S., Jones, B. F., & Uzzi, B. (2007). The increasing dominance of teams in production of

knowledge. *Science*, *316*(5827), 1036–1039. https://doi.org/10.1126/science.1136099

Xu, F., Wu, L., & Evans, J. (2022). Flat teams drive scientific innovation. *Proceedings of the National Academy of Sciences*, *119*(23), Article e2200927119. https://doi.org/10.1073/pnas.2200927119

Xu, H., Liu, H., Leng, Y., & Ding, Y. (2025). *Adapting to LLMs: How insiders and outsiders reshape scientific knowledge production* (arXiv:2505.12666). arXiv. https://doi.org/10.48550/arXiv.2505.12666

Yang, S., Wolfram, D., & Wang, F. (2017). The relationship between the author byline and contribution lists: A comparison of three general medical journals. *Scientometrics*, *110*(3), 1273–1296. https://doi.org/10.1007/s11192-016-2239-0

Yang, X., Ke, Z., Xiao, X., Ke, Q., Gao, F., & Zhang, H. (2026). Conservative adventurers have more future academic impact. *Scientometrics*, *131*(9), 5903–5926. https://doi.org/10.1007/s11192-026-05722-x

Yu, X., Szymanski, B. K., & Jia, T. (2021). Become a better you: Correlation between the change of research direction and the change of scientific performance. *Journal of Informetrics*, *15*(3), Article 101193. https://doi.org/10.1016/j.joi.2021.101193

Zeng, A., Fan, Y., Di, Z., Wang, Y., & Havlin, S. (2021). Fresh teams are associated with original and multidisciplinary research. *Nature Human Behaviour*, *5*(10), 1314–1322. https://doi.org/10.1038/s41562-021-01084-x

Zeng, A., Fan, Y., Di, Z., Wang, Y., & Havlin, S. (2022). Impactful scientists have higher tendency to involve collaborators in new topics. *Proceedings of the National Academy of Sciences*, *119*(33), Article e2207436119. https://doi.org/10.1073/pnas.2207436119

Zeng, A., Shen, Z., Zhou, J., Fan, Y., Di, Z., Wang, Y., Stanley, H. E., & Havlin, S. (2019). Increasing trend of scientists to switch between topics. *Nature Communications*, *10*(1), Article 3439. https://doi.org/10.1038/s41467-019-11401-8

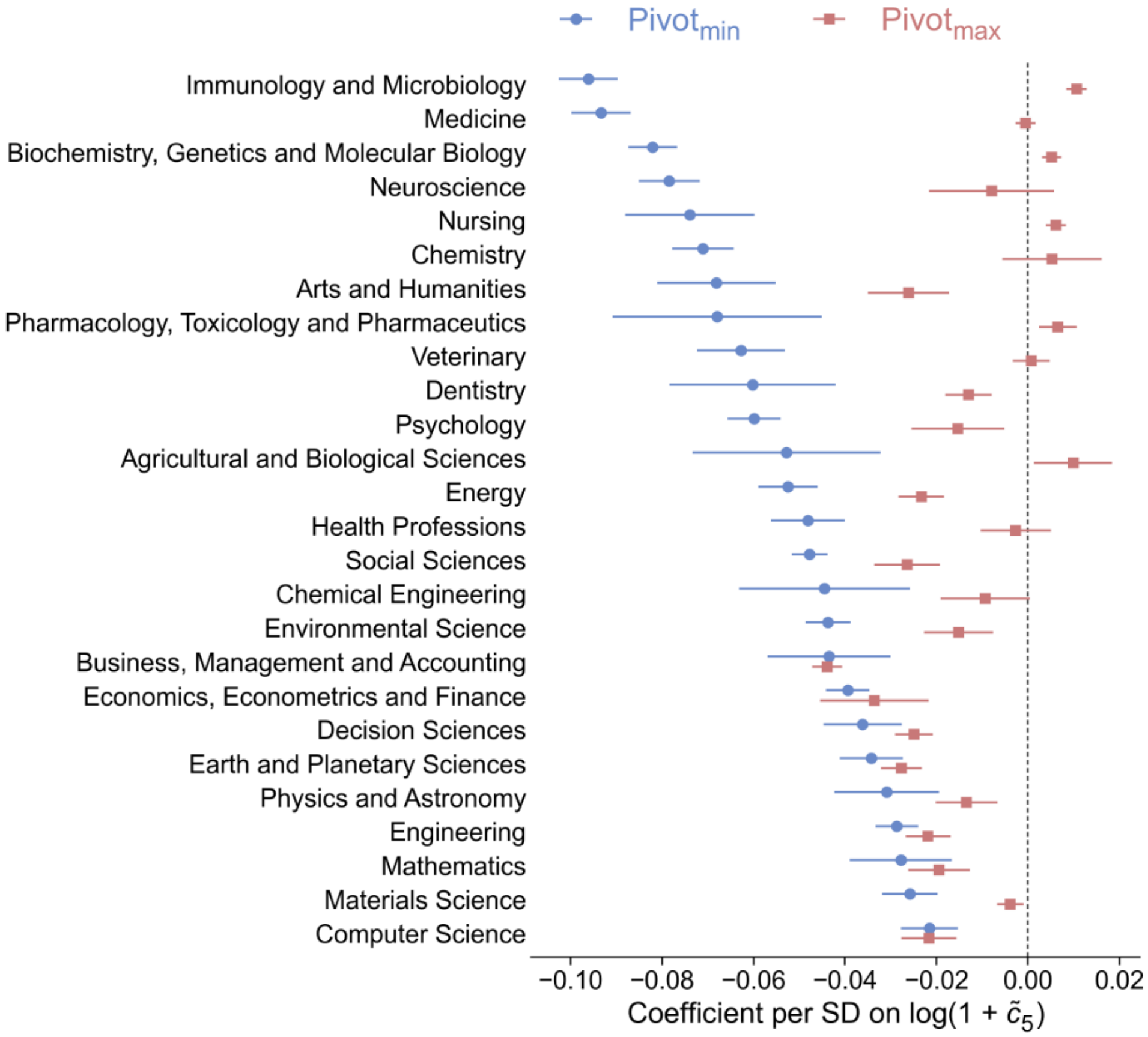

**Figure S1.** Coefficients of standardized team minimum and maximum pivots by field. Each row reports a separate regression of $\log(1 + \tilde{c}_5)$ estimated within one OpenAlex field, with year–subfield and team-size fixed effects and the log of the mean number of prior papers per author as controls (Equation 4). Error bars show 95% confidence intervals.

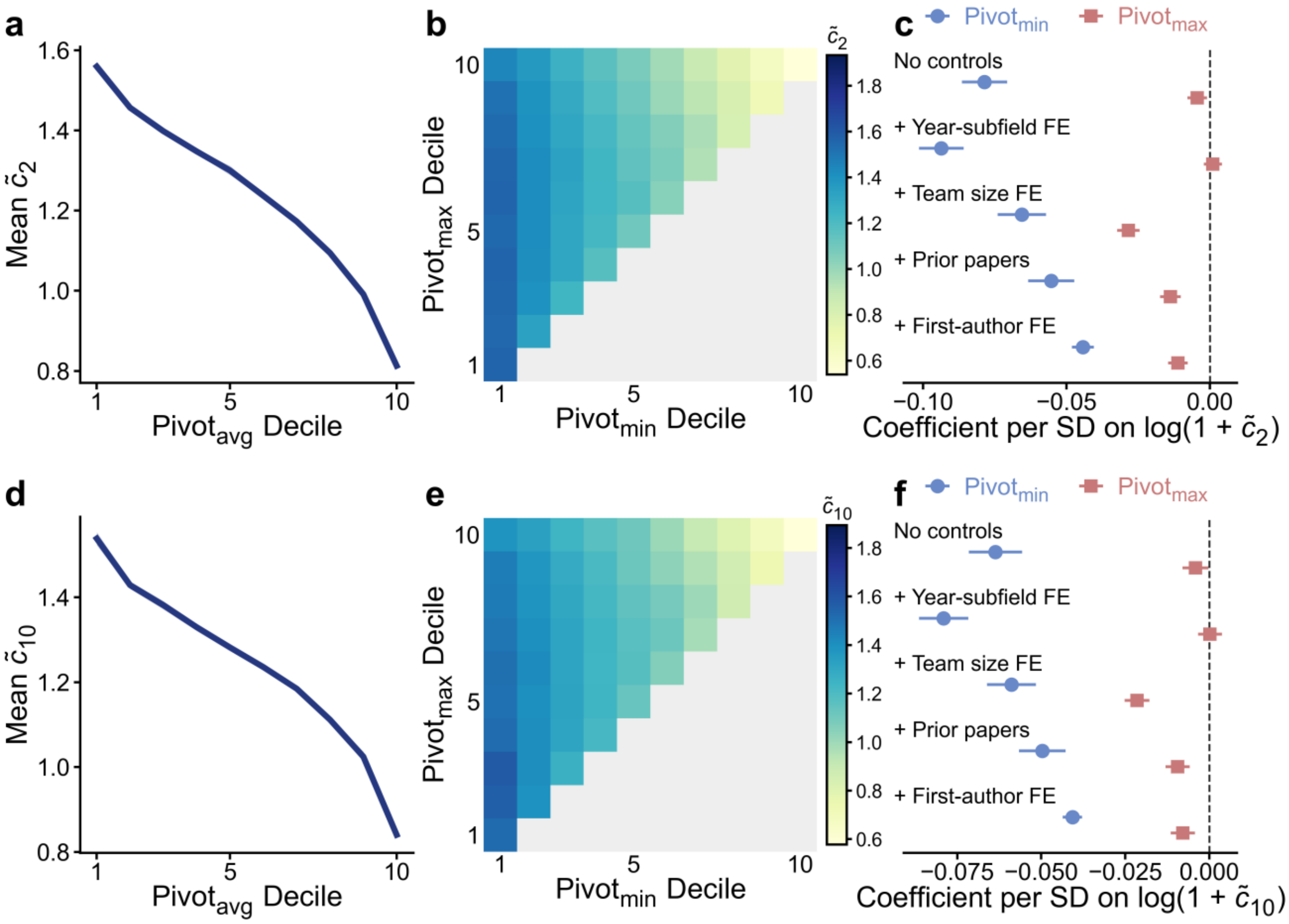

**Figure S2**. Robustness to alternative citation windows: two-year citations **(a–c)** and ten-year citations for papers published in or before 2015 **(d–f)**. Panels as in Figure 2.

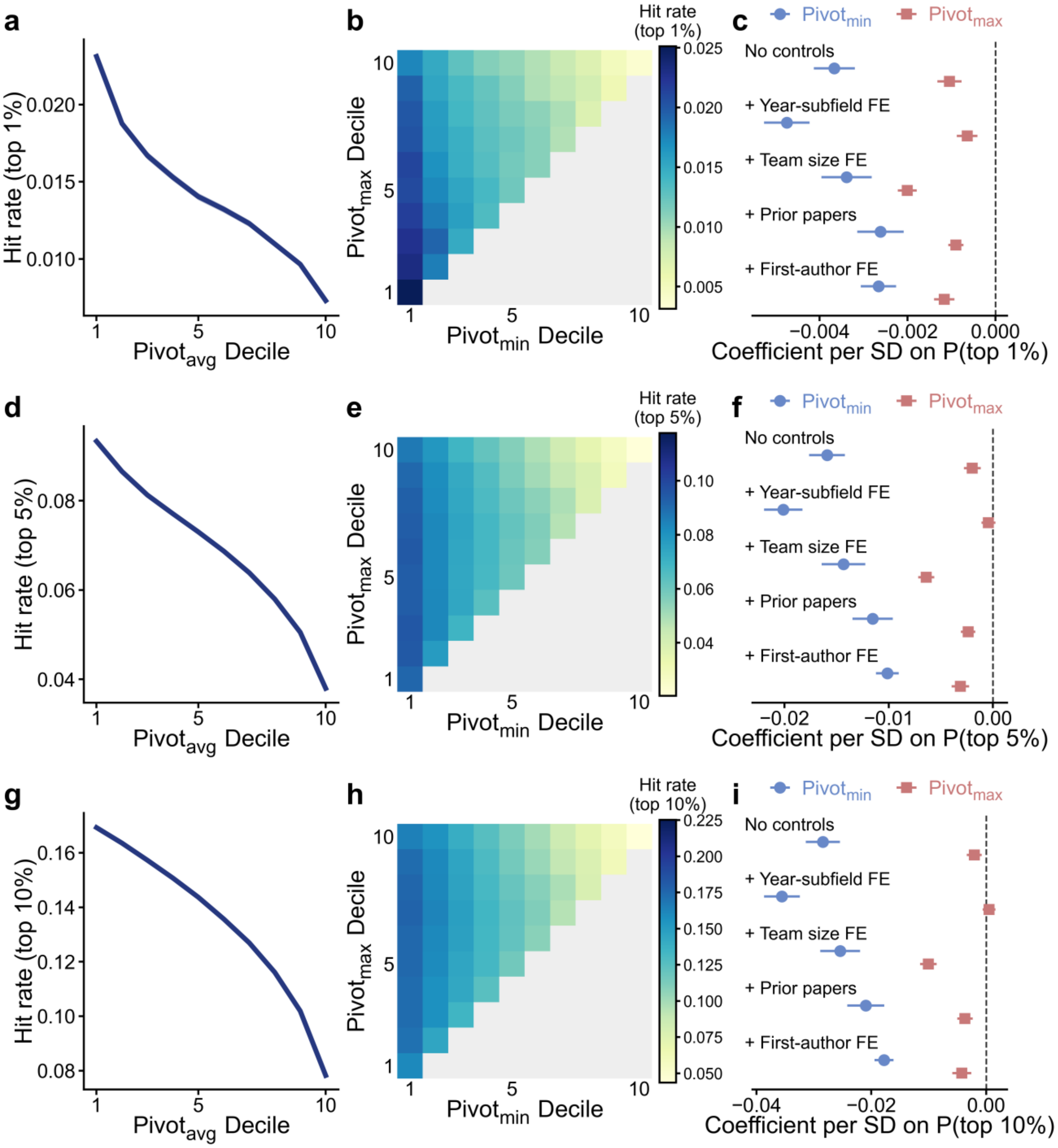

**Figure S3**. Robustness to alternative definitions of a hit paper. Hit papers rank in the top 1% **(a–c)**, 5% **(d–f)**, or 10% **(g–i)** by five-year citation count within their publication year and subfield. Panels as in Figure 2. Plots show hit rates. Linear probability models use a binary hit indicator.

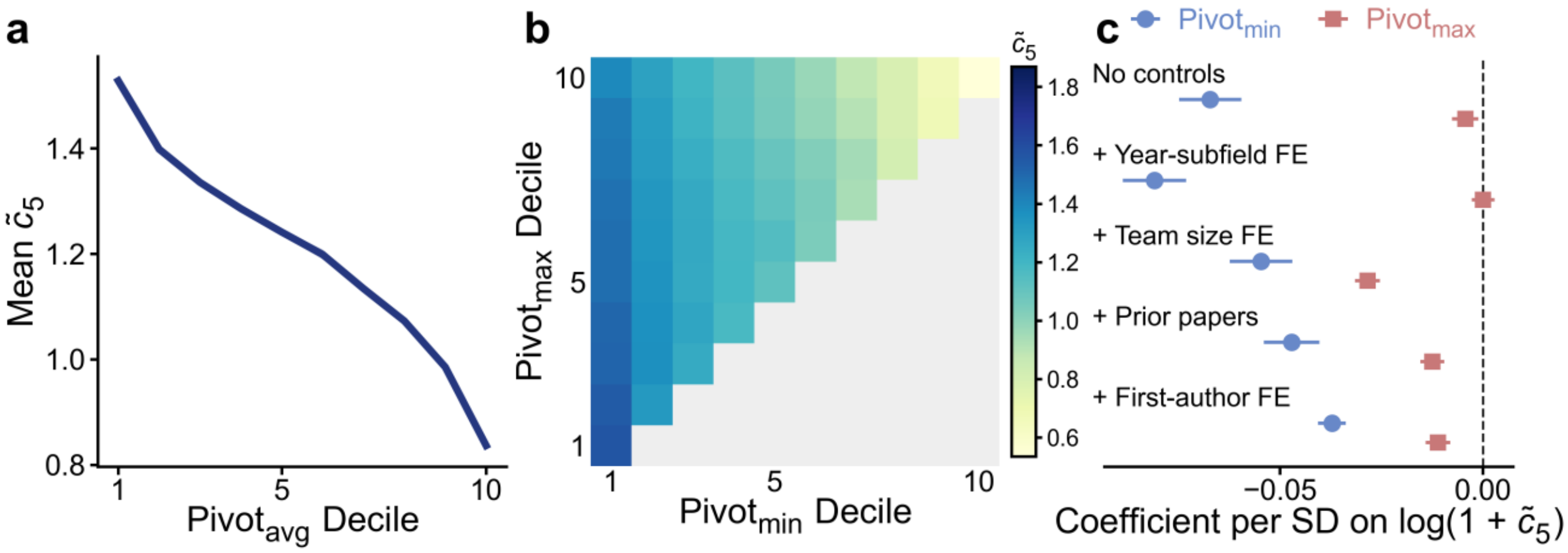

**Figure S4**. Robustness to measuring pivot against each author’s full prior publication history instead of the preceding five years. Panels as in Figure 2.

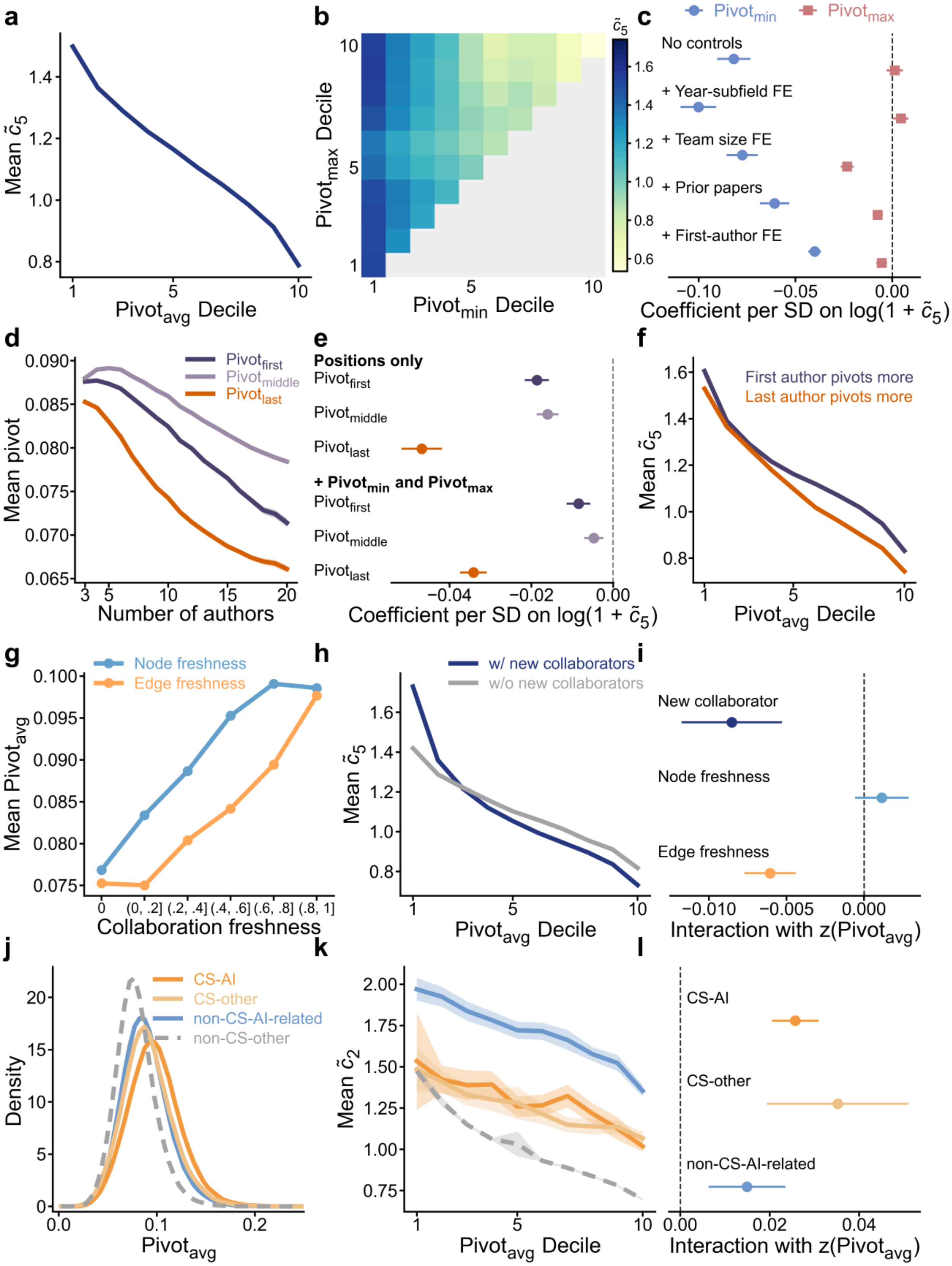

a
Mean $\tilde{c}_5$
1.4
1.2
1.0
0.8
1 5 10
$Pivot_{avg}$ Decile

b
$Pivot_{max}$ Decile
10
5
1
1 5 10
$Pivot_{min}$ Decile
$\tilde{c}_5$
1.6
1.4
1.2
1.0
0.8
0.6

c
$Pivot_{min}$
$Pivot_{max}$
No controls
+ Year-subfield FE
+ Team size FE
+ Prior papers
+ First-author FE
−0.10 −0.05 0.00
Coefficient per SD on $\log(1 + \tilde{c}_5)$

d
Mean pivot
0.090
0.085
0.080
0.075
0.070
0.065
$Pivot_{first}$
$Pivot_{middle}$
$Pivot_{last}$
3 5 10 15 20
Number of authors

e
**Positions only**
$Pivot_{first}$
$Pivot_{middle}$
$Pivot_{last}$
**+ $Pivot_{min}$ and $Pivot_{max}$**
$Pivot_{first}$
$Pivot_{middle}$
$Pivot_{last}$
−0.04 −0.02 0.00
Coefficient per SD on $\log(1 + \tilde{c}_5)$

f
Mean $\tilde{c}_5$
1.6
1.4
1.2
1.0
0.8
First author pivots more
Last author pivots more
1 5 10
$Pivot_{avg}$ Decile

g
Mean $Pivot_{avg}$
0.100
0.095
0.090
0.085
0.080
0.075
Node freshness
Edge freshness
0 (0, .2] (.2, .4] (.4, .6] (.6, .8] (.8, 1]
Collaboration freshness

h
Mean $\tilde{c}_5$
1.6
1.4
1.2
1.0
0.8
w/ new collaborators
w/o new collaborators
1 5 10
$Pivot_{avg}$ Decile

i
New collaborator
Node freshness
Edge freshness
−0.010 −0.005 0.000
Interaction with $z(Pivot_{avg})$

j
Density
20
15
10
5
0
CS-AI
CS-other
non-CS-AI-related
non-CS-other
0.0 0.1 0.2
$Pivot_{avg}$

k
Mean $\tilde{c}_2$
2.00
1.75
1.50
1.25
1.00
0.75
1 5 10
$Pivot_{avg}$ Decile

l
CS-AI
CS-other
non-CS-AI-related
0.00 0.02 0.04
Interaction with $z(Pivot_{avg})$

**Figure S5**. Robustness to including papers with missing author pivots, with each missing pivot replaced by the mean author pivot for the same year and subfield. Papers in which no author has an observed pivot are excluded, and panels a–c use papers with at least two authors with observed pivots. Panels as in Figures 2 **(a–c)**, 3 **(d–f)**, 4 **(g–i)**, and 5 **(j–l)**.

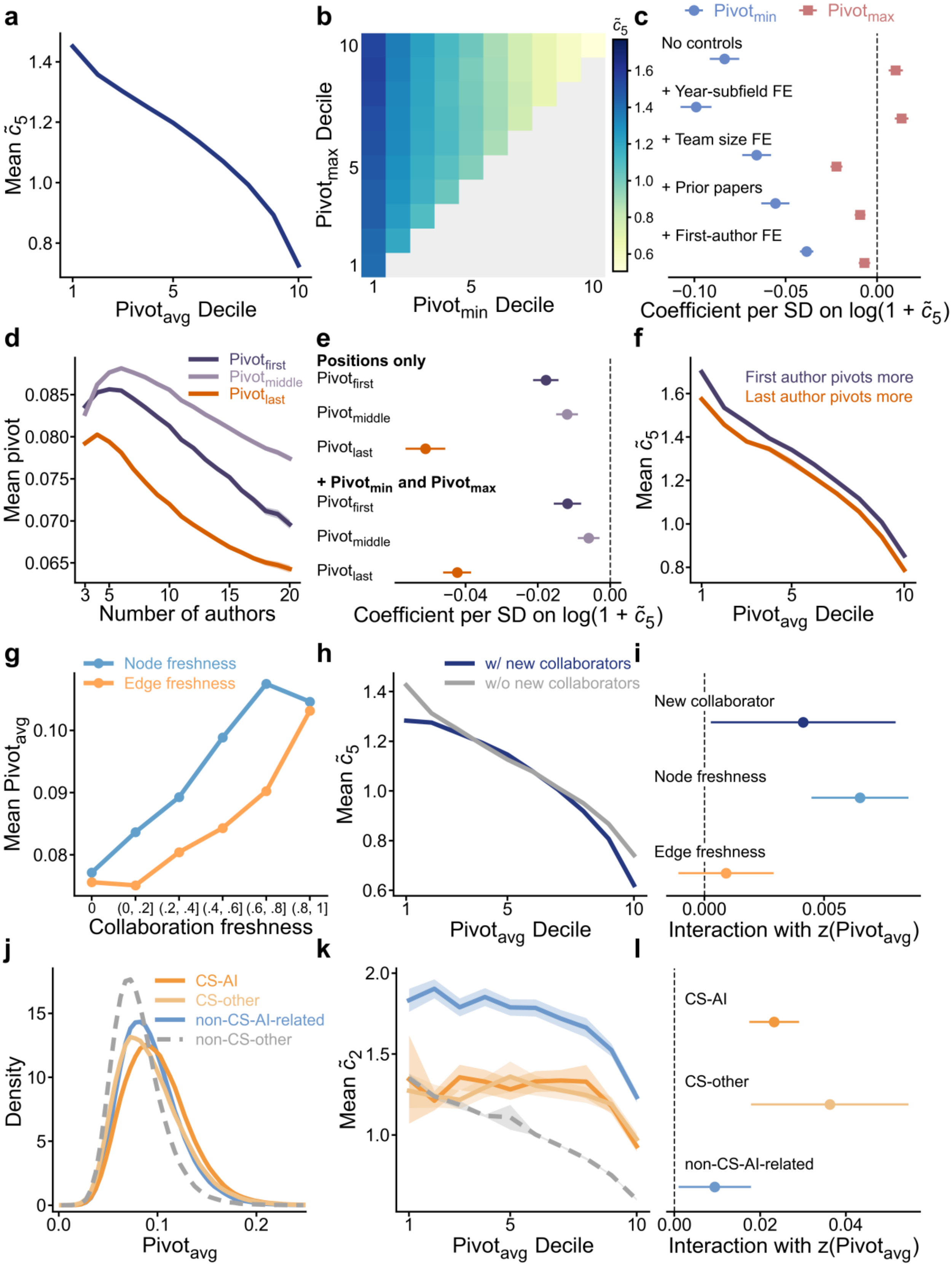

a
Mean $\tilde{c}_5$
1.4
1.2
1.0
0.8
1 5 10
$Pivot_{avg}$ Decile

b
$Pivot_{max}$ Decile
10
5
1
1 5 10
$Pivot_{min}$ Decile
$\tilde{c}_5$
1.6
1.4
1.2
1.0
0.8
0.6

c
$Pivot_{min}$
$Pivot_{max}$
No controls
+ Year-subfield FE
+ Team size FE
+ Prior papers
+ First-author FE
−0.10 −0.05 0.00
Coefficient per SD on $\log(1 + \tilde{c}_5)$

d
$Pivot_{first}$
$Pivot_{middle}$
$Pivot_{last}$
Mean pivot
0.085
0.080
0.075
0.070
0.065
3 5 10 15 20
Number of authors

e
Positions only
$Pivot_{first}$
$Pivot_{middle}$
$Pivot_{last}$
+ $Pivot_{min}$ and $Pivot_{max}$
$Pivot_{first}$
$Pivot_{middle}$
$Pivot_{last}$
−0.04 −0.02 0.00
Coefficient per SD on $\log(1 + \tilde{c}_5)$

f
First author pivots more
Last author pivots more
Mean $\tilde{c}_5$
1.6
1.4
1.2
1.0
0.8
1 5 10
$Pivot_{avg}$ Decile

g
Node freshness
Edge freshness
Mean $Pivot_{avg}$
0.10
0.09
0.08
0 (0, .2] (.2, .4] (.4, .6] (.6, .8] (.8, 1]
Collaboration freshness

h
w/ new collaborators
w/o new collaborators
Mean $\tilde{c}_5$
1.4
1.2
1.0
0.8
0.6
1 5 10
$Pivot_{avg}$ Decile

i
New collaborator
Node freshness
Edge freshness
0.000 0.005
Interaction with $z(Pivot_{avg})$

j
CS-AI
CS-other
non-CS-AI-related
non-CS-other
Density
15
10
5
0
0.0 0.1 0.2
$Pivot_{avg}$

k
Mean $\tilde{c}_2$
2.0
1.5
1.0
1 5 10
$Pivot_{avg}$ Decile

l
CS-AI
CS-other
non-CS-AI-related
0.00 0.02 0.04
Interaction with $z(Pivot_{avg})$

**Figure S6**. Robustness to including papers with missing author pivots. Team pivot measures use only observed pivots. We exclude papers with no observed pivot and control for the share of authors with observed pivots in all regressions. Panels a–c use papers with at least two authors with observed pivots; panels d–f use papers in which the first, last, and at least one middle author has observed pivots, with the middle-author pivot averaged over those observed. Panels as in Figures 2 **(a–c)**, 3 **(d–f)**, 4 **(g–i)**, and 5 **(j–l)**.

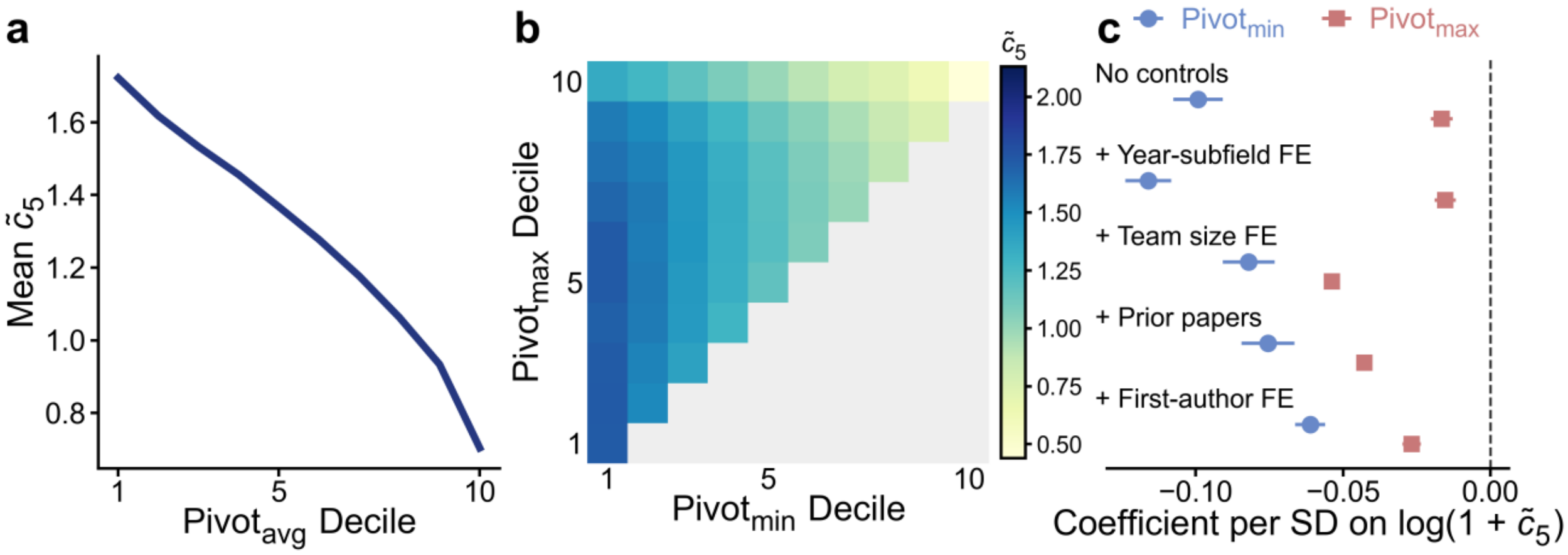

**Figure S7**. Robustness to measuring pivot using the distribution of journals cited by each paper instead of SPECTER2 embeddings. Panels as in Figure 2.

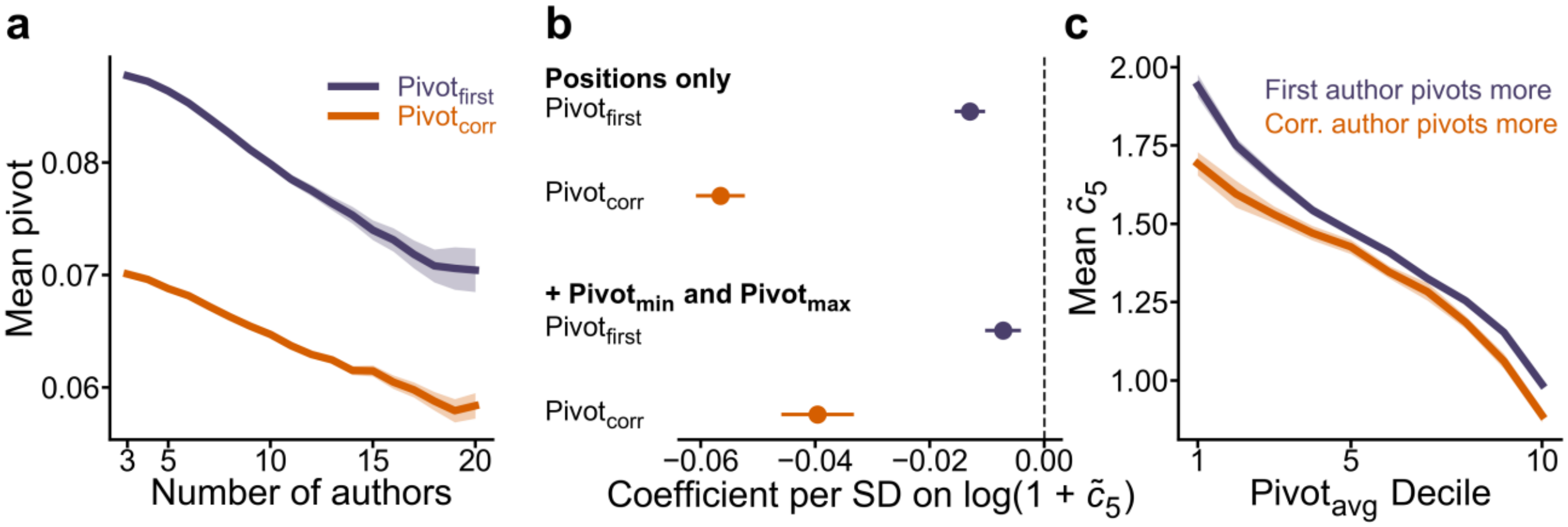

**Figure S8**. Robustness to using corresponding authors instead of last authors, averaging their pivots when a paper has multiple corresponding authors. Papers whose first author is also a corresponding author are excluded. Panels as in Figure 3, without middle authors.

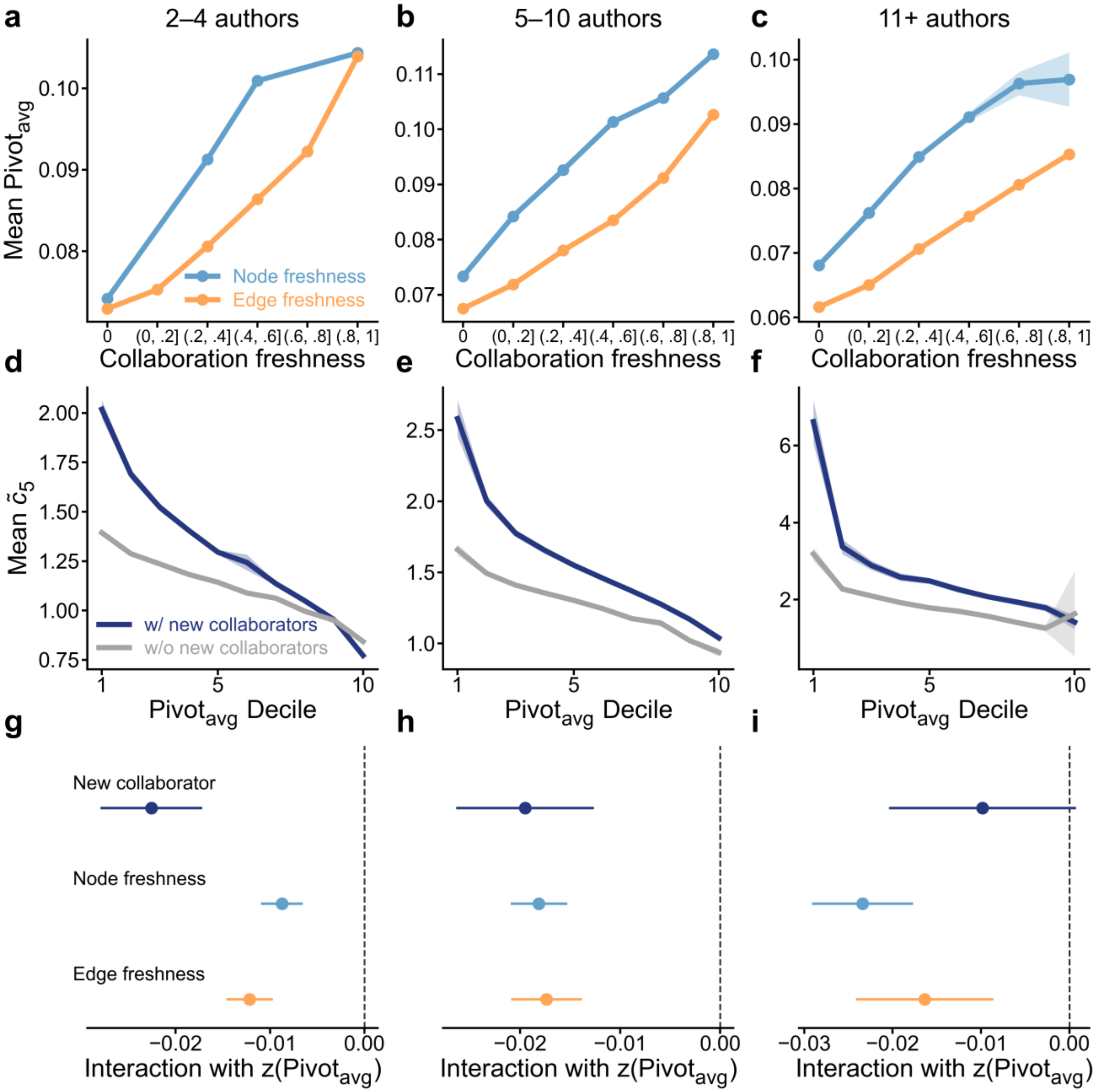

**Figure S9**. New collaboration and the pivot penalty by team size: 2–4 authors **(a, d, g)**, 5–10 authors **(b, e, h)**, and 11 or more authors **(c, f, i)**. Rows correspond to panels a–c of Figure 4, respectively.

**Table S1.** Terms searched in titles and abstracts to identify AI-related papers outside computer science.

| |
| --- |
| AI-generated content, AIGC, artificial intelligence, artificial intelligence generated content, chat-gpt, ChatGPT, deep learning, GenAI, generative AI, generative artificial intelligence, generative language model, generative language models, generative pre-trained transformer, generative pre-trained transformers, GPT-2, GPT-3, GPT-3.5, GPT-4, GPT-4o, large language model, large language models, LLM, LLMs, machine learning, natural language processing, neural net, neural network, neural networks, NLP |